%% file: main.tex
\documentclass[ASNA,twocolumn]{USG}
\usepackage{graphicx,booktabs,amsmath,url,placeins}
\makeatletter
\def\@@articletype{{\arttypefont\bfseries\@articletype}}
\def\biiidraftfoot{\normalfont\scriptsize Author review draft\hfil\thepage}
\let\oddfoot@titlepage@info\biiidraftfoot
\let\evenfoot@titlepage@info\biiidraftfoot
\let\oddhead@headings@info\biiidraftfoot
\let\evenhead@headings@info\biiidraftfoot
\makeatother
\graphicspath{{./}}
\articletype{RESEARCH ARTICLE -- AUTHOR REVIEW DRAFT}
\received{}\revised{}\accepted{}
\journal{Concurrency and Computation: Practice and Experience}
\volume{}\copyyear{2026}\startpage{1}\articledoi{}
\newcommand{\widefigurecaption}{\hsize=\textwidth\linewidth=\textwidth\ifdefined\capwidth\capwidth=\textwidth\fi}
\NewCommandCopy{\USGtitle}{\title}
\RenewDocumentCommand{\title}{om}{%
  \USGtitle{#2}%
  \IfValueT{#1}{\titlemark{#1}}%
}

\begin{document}
\title[Mamba Inference on a Programmable CGLA]{Design and Evaluation of Mamba Inference on a Programmable CGLA}
\author[1]{Takuto Ando}[https://orcid.org/0009-0005-1873-869X]
\author[1]{Yasuhiko Nakashima}[https://orcid.org/0000-0002-9457-5061]
\authormark{ANDO AND NAKASHIMA}
\address[1]{Graduate School of Science and Technology, Nara Institute of Science and Technology, Nara, Japan}
\corres{Takuto Ando (\email{antaku7585@gmail.com})}
\abstract[ABSTRACT]{
As artificial intelligence (AI) applications have expanded in recent years, the computational cost and power consumption of inference have become concerns.
The high memory requirements of Transformer architectures have drawn attention to state-space models such as Mamba, which require little memory during generation.
Mamba carries a fixed-size recurrent state from one token to the next.
A graphics processing unit (GPU) exploits parallelism in conventional AI models.
However, the recurrent dependence in Mamba prevents GPUs from parallelizing state updates across tokens.
This dependence limits energy efficiency during generation.
The CPU-Grounded Linear Array (CGLA) is a general-purpose programmable coarse-grained reconfigurable array (CGRA).
Its pipeline suits these ordered updates because each processing element passes intermediate results to the next.
We implement Mamba-130M inference on a field-programmable gate array (FPGA) prototype of the CGLA and evaluate token generation.
We group independent projection rows into a single call and reuse the packed weights in direct memory access (DMA) buffers within each request.
Together, these changes reduced the median model-compute time for generating 128 tokens from 732 to 167 s on the prototype.
The projected efficiency of the CGLA application-specific integrated circuit (ASIC) subsystem is 0.64 tokens per joule, compared with 0.19 for the RTX 4090 system at nominal power.
The CGLA value is $3.4\times$ that of the RTX 4090 and close to the 0.63 tokens per joule of the Jetson AGX Orin.
}
\maketitle
\section{Introduction}
\label{sec:new1}

In recent years, generative AI and large language models have come into use in interactive services and sequential-data applications.
However, each additional token requires another round of projections and state updates, so computation, memory access, and energy demand grow with the generated sequence~\cite{luccioni2024power,samsi2023watts}.
The Graphics Processing Unit (GPU) provides high parallel throughput for AI inference, but conventional models running on GPUs consume substantial power and memory.
Power-constrained systems can therefore benefit from state-space models (SSMs), which use little memory during generation.

In a Transformer, self-attention has quadratic computational cost over the full sequence, and the key-value (KV) cache grows during decoding.
In contrast, Mamba scans the sequence once and carries a fixed-size recurrent state from one token to the next~\cite{mamba1}.
The input at each token determines how Mamba updates this state and how the updated state contributes to the output.
Mamba combines projections and convolution with these state updates, whose dependence on the previous state limits their parallelism on a GPU.

\begin{figure}[t]
\centering
\includegraphics[width=\columnwidth]{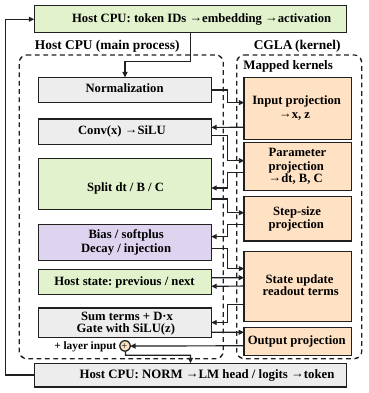}
\caption{Division of work between the host and CGLA in Mamba inference, where calls to CGLA compute projections and elementwise state updates.}
\label{fig:application_overview}
\end{figure}

Fixed-function application-specific integrated circuits (ASICs) specialize their circuits to improve energy efficiency.
Programmable GPUs offer flexibility but consume substantial power.
For Mamba, the hardware must support both dense projections and recurrent updates that follow token order.
Coarse-grained reconfigurable arrays (CGRAs) use configurable arithmetic and data paths to balance specialization and flexibility~\cite{cgra_survey_energy}.
The CPU-Grounded Linear Array (CGLA) is a general-purpose programmable CGRA that uses the same processing elements (PEs) and local memories for independent projections and recurrent updates~\cite{imax_access}.
We therefore choose the CGLA for this power-constrained workload.
Figure~\ref{fig:application_overview} shows the projections and state updates on CGLA and the remaining Mamba operations on the host.

Previous accelerators designed for Mamba use quantization, operator fusion, or speculative decoding~\cite{lightmamba,specmamba2025}.
We compare projection grouping and weight reuse across matched CGLA configurations with the same Mamba-130M checkpoint and arithmetic order.
We group independent projection rows in one call and preserve each row's accumulation order.
We also reuse packed weights in direct memory access (DMA) buffers within each request to avoid repeated host preparation.
The host continues to manage the recurrent state.

We propose two software techniques to accelerate Mamba inference on the existing CGLA hardware.
The main contributions of this paper are as follows:
\begin{itemize}
\item We identify the hard32 operand and accumulation-order constraints for mapping independent projection rows and recurrent state updates to CGLA.
Each projection row preserves its accumulation order, and each state update preserves the multiplier operand positions and the dependence on the previous token.
\item We propose two software acceleration techniques using DMA buffers.
(1) With mixed-width projection grouping, we pack independent projection rows into one block per CGLA call.
(2) With weight reuse, we keep the packed weights in the same DMA buffer throughout a request.
For the parameter projection, wider groups reduce the number of calls, but padding and buffer capacity limit the useful group width.
\item We implement Mamba inference on the CGLA and evaluate it through token generation.
Across five matched blocks on the field-programmable gate array (FPGA) prototype, grouping reduces CGLA calls by 92.5\% for 128 generated tokens.
DMA-buffer weight reuse shortens model-compute time by a further 41.2\% with the same number of calls.
The projected energy per request is 201 J for the CGLA ASIC subsystem, compared with 676 J for the RTX 4090 system at nominal power.
The corresponding efficiencies are 0.64 and 0.19 tokens per joule, giving the projected CGLA subsystem $3.4\times$ the RTX 4090 efficiency.
\end{itemize}

The rest of this paper is organized as follows.
Section~\ref{sec:new2} describes the model and architecture.
Section~\ref{sec:new3} describes the hardware arithmetic, ordered mappings, and weight reuse.
Section~\ref{sec:new4} presents the comparison of the matched configurations, analyzes software costs, verifies the numerical results, and compares performance and energy across platforms.
Section~\ref{sec:new5} discusses the results, limitations and future directions.
Section~\ref{sec:new6} concludes the paper.

\section{Background and Related Work}
\label{sec:new2}

\subsection{Selective State-Space Models}
\label{sec:new2_1}
\label{sec:road_related}

A selective state-space model scans the input sequence once and passes a fixed-size recurrent state from each token to the next~\cite{mamba1}.
High-order polynomial projection operators (HiPPO) and the structured state space sequence model (S4) represent sequence history through recurrent memory and structured state updates.
Diagonal state spaces (DSS) and the diagonal structured state space model (S4D) simplify the state matrices, while simplified state space layers (S5) use parallel scans~\cite{hippo,s4,dss,s4d,s5}.
Linear attention, the Linear Recurrent Unit, and gated linear attention also support recurrent evaluation~\cite{linearattention,lru2023,gla2024}.

Mamba makes state-space parameters input-dependent, allowing the model to select information as tokens arrive~\cite{mamba1}.
Its hardware-aware scan limits expanded-state transfers between GPU memory levels.
Mamba-2 uses structured state-space duality (SSD) to connect SSMs and attention and reformulate the core computation~\cite{mamba2}.

Other work changes the numerical representation or checkpoint structure of Mamba.
Quamba controls activation outliers during quantization, and Quamba2 clusters recurrence inputs and rearranges weights for group quantization~\cite{quamba,quambatwo}.
MambaQuant aligns channel variances through rotations, and Q-Mamba separately scales state and channel dimensions during quantization~\cite{mambaquant2025,qmamba2025}.
Mamba-Shedder removes selected components from Mamba and hybrid models~\cite{shedder2025}.
We use Mamba-130M and group independent projection rows while preserving per-output reduction order and the order of recurrent updates.

\subsection{Mamba Inference Accelerators}

\begin{table*}[t]
\centering\small
\setlength{\tabcolsep}{3pt}
\caption{Qualitative comparison of SSM acceleration methods, including our own, by arithmetic, operator mapping, storage and data movement.}
\label{tab:mamba_accelerators}
\begin{tabular*}{\textwidth}{@{\extracolsep{\fill}}lp{0.36\textwidth}p{0.36\textwidth}@{}}
\toprule
Method & Arithmetic and operator mapping & Storage and data movement \\
\midrule
MARCA~\cite{marca} & reduction tree switched between linear and element-wise execution & buffers shared within and between operations \\
MARCA-v2~\cite{marcavtwo} & column-wise SSM sparsity, metadata-guided control for sparse element-wise execution & -- \\
SSMA~\cite{ssma2025} & tile-stationary recurrent dataflow, operator fusion & reduced intermediate state storage \\
LightMamba~\cite{lightmamba} & rotation-assisted and power-of-two quantization, partial unrolling, computation reordering & FPGA tiling and fusion \\
Pimba~\cite{pimba} & quantized state-update engines & near-memory placement, processing unit shared between two banks \\
Fine-grained fusion~\cite{finegrainedfusion} & fusion schedules for SSM prefill & memory allocation reducing intermediate storage \\
SpecMamba~\cite{specmamba2025} & speculative decoding, state backtracking, linear and SSM execution overlapped & first-in, first-out verification \\
FastMamba~\cite{fastmamba2025} & quantized vector processing on FPGA, nonlinear approximation & -- \\
STEAM-SSM~\cite{steamssm2026} & tiling of the Mamba-2 SSM block & intermediate results forwarded on chip \\
This work & ordered hard32, R28/R60 projection-row groups per call to the CGLA & per-request DMA-buffer weight reuse, recurrent state on Host \\
\bottomrule
\end{tabular*}
\par\smallskip
\begin{minipage}{\textwidth}\fontsize{8}{9.5}\selectfont
Mamba-2 operator structures differ from the Mamba-130M execution evaluated here.
Dashes denote aspects not characterized in the cited discussion.
\end{minipage}
\end{table*}

Table~\ref{tab:mamba_accelerators} shows prior accelerators that use sparsity or quantization, operator fusion or scheduling, and data reuse near compute units.
Error analysis for summation and accurate dot-product algorithms show that floating-point results depend on evaluation order and arithmetic~\cite{higham1993,ogita2005}.
We therefore compare mappings at a fixed order against a hard32 reference defined by the target arithmetic.

FlashAttention tiles transfers, and PagedAttention manages the KV cache~\cite{flashattention,pagedattention}.
In our prior evaluation of Mamba-family kernels on the CGLA~\cite{mcsoc2026}, we identified projection matrix-vector operations as a primary bottleneck in SSM processing.
In our implementation, packed projection weights remain fixed in DMA buffers for one request, while the recurrent state changes with each token under host control.

\subsection{CGRAs and the CGLA Accelerator}
\label{sec:new2_2}

CGRAs provide programmable arithmetic resources and datapaths that allow flexible operator mapping and communication~\cite{cgra_survey_energy}.
Programmability in spatial architectures involves both communication and the mapping of operations to resources.
The Architecture for Dynamically Reconfigurable Embedded Systems (ADRES) couples very long instruction word (VLIW) control to a reconfigurable matrix, and HyCUBE changes CGRA communication through reconfigurable multi-hop interconnects~\cite{adres2003,hycube2017}.
Spatial maps computation and memory using a language and compiler, and TVM exposes fusion and hardware primitives~\cite{spatial2018,tvm2018}.
CGRA studies examine programmable routing and processing resources~\cite{cgra_survey_energy}.

The mapping also determines where data can be reused.
Eyeriss uses row-stationary dataflow, and Timeloop evaluates mappings jointly with memory hierarchies~\cite{eyeriss,timeloop}.
Modeling Accelerator Efficiency via Spatio-Temporal Reuse and Occupancy (MAESTRO) models reuse and data staging to relate dataflow choices to accelerator costs~\cite{maestro2019}.
Roofline relates arithmetic throughput to memory bandwidth~\cite{roofline}.

\begin{figure*}[t]
\centering
\includegraphics[width=\textwidth]{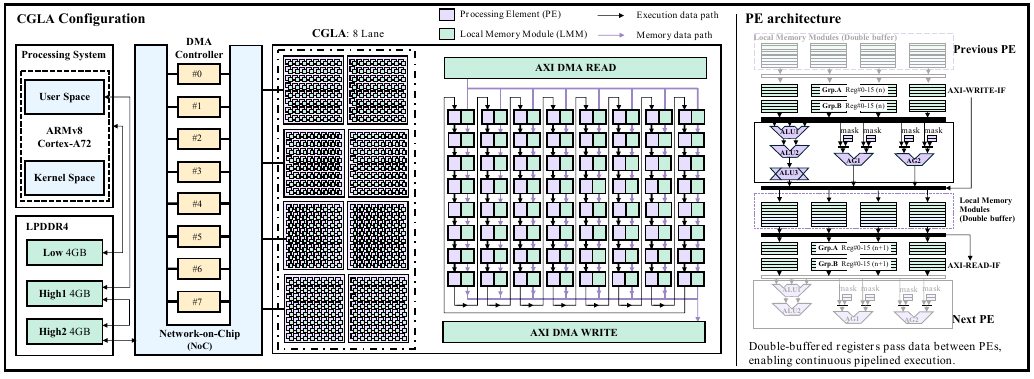}
\widefigurecaption
\caption{Four-board CGLA prototype (host, direct memory access, eight lanes) and processing element datapath (arithmetic logic units, register banks, local memory).}
\label{fig:cgla_system}
\label{fig:cgla_pe}
\end{figure*}

Unlike dedicated Mamba hardware, CGLA is a general-purpose programmable CGRA.
Its PEs alternate with local memory modules (LMMs) in a one-dimensional array~\cite{imax_access}.
Kernels use the existing C/C++ compiler and library interfaces for pipelined execution.
Figure~\ref{fig:cgla_system} shows the prototype host connection and the PE datapath.

On the FPGA prototype, the network-on-chip (NoC) connects the Arm Cortex-A72 host to the accelerator.
Each PE contains register banks, three arithmetic logic units (ALUs), two address generators, masks and double-buffered local memory.
Successive pipeline stages exchange data through the PE interconnects and local memories.

The host writes inputs to DMA buffers.
For each call, the host controls array configuration (CONF) and DMA loading of operands into LMM (LOAD).
The array computes on these operands (EXEC), and DMA returns results from LMM to the DMA output buffers (DRAIN).
For burst transfers, the host specifies the starting address and length of a contiguous block.
We retain packed projection weights in DMA buffers across forward passes within a request.

We evaluated Qwen3 inference on the CGLA FPGA prototype~\cite{ref:cgla_llm}.
From FPGA timings, synthesis-based ASIC power estimates and nominal GPU power budgets, we estimated lower energy for the projected CGLA ASIC than for the GPUs.
In separate work, we offloaded aligned segments of Whisper dot products to CGLA~\cite{ando2026whisper_ccpe}.
The host CPU processed the remaining segments concurrently.
Akabe et al. demonstrated general-purpose acceleration by evaluating fast Fourier transforms and merge sort on the IMAX3 array~\cite{imax_access}.
We extend the use of CGLA to inference with the Mamba state-space model.

\section{Implementation of Mamba on CGLA}
\label{sec:new3}

\begin{figure}[t]
\centering
\includegraphics[width=\columnwidth]{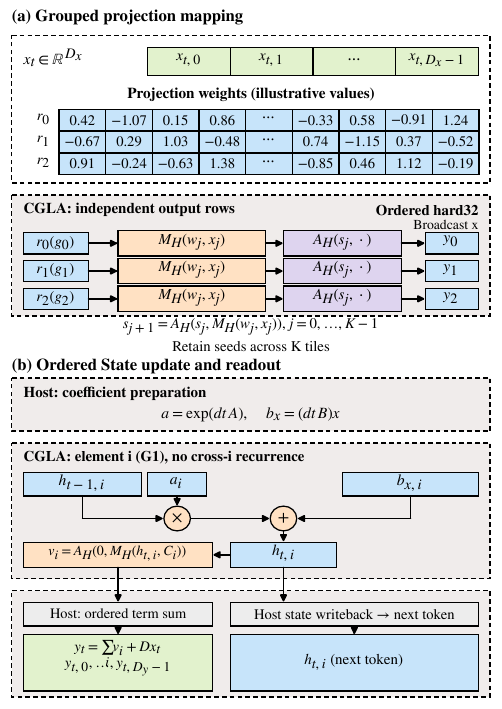}
\caption{Logical dataflow for projections and state updates, with illustrative weights.
Projection rows preserve hard32 accumulation order, and the updated state feeds the readout.}
\label{fig:mapping_overview}
\end{figure}

This section describes the implementation of Mamba inference on CGLA.
As shown in Figure~\ref{fig:application_overview}, the host controls inference and assigns matrix-vector projections and elementwise state updates to CGLA.
The host itself executes convolution, nonlinearities, readout summation, and residual connections.
Figure~\ref{fig:mapping_overview} shows how we map independent projection rows and update each recurrent state element from its previous value.
R$n$ denotes a projection kernel that processes $n$ output rows per call.
We use R4 as the baseline, R28 and R60 for grouped projections, and G1 for single-stream state updates.

\subsection{Hardware Arithmetic}
\label{sec:new3_1}
\label{sec:road_design}

The CGLA hardware floating-point multiplier (hereafter \texttt{hard32}) truncates internal partial-product bits to reduce circuit size.
Even with the same evaluation order, truncation can cause slight differences from IEEE single-precision floating-point (FP32) results.
We therefore check bitwise agreement with the hardware arithmetic reference and calculate relative error against ordered IEEE FP32 with fused multiply-add contraction disabled.

Let $M_H(a,b)$ and $A_H(a,b)$ denote the hardware multiply and add operations.
Consider a projection row of input dimension $K$ with weights $w_j$ and activations $x_j$.
We set $s_0=0$ and compute $s_{j+1}=A_H(s_j,M_H(w_j,x_j))$ for $0\le j<K$.
The kernel keeps the multiply and add separate and accumulates in ascending $K$ order across tiles~\cite{goldberg}.
For each recurrent state element with previous state $h$, decay $a$, injection $b_x$, readout coefficient $c$, and readout addend $y_{\mathrm{in}}$, the state kernel computes
\begin{align}
 h' &= A_H(M_H(h,a),b_x),\\
 v &= A_H(y_{\mathrm{in}},M_H(h',c)),
\end{align}
where Figure~\ref{fig:mapping_overview} illustrates the case $y_{\mathrm{in}}=0$.

We fix the multiplier operand positions, preserve ascending-$K$ accumulation within each projection row across tiles, and apply state updates in token order.
Independent projection rows and independent state elements within a token can execute together under these constraints.
We observed a relative product difference of approximately $6.5\times10^{-8}$ when swapping the weight and activation across six sparse $4\times48$ runs on the CGLA prototype.\footnote{With $w=-0.05419921875$ and $x=-0.033203125$, the products $M_H(w,x)$ and $M_H(x,w)$ were $0.0017995834350585938$ and $0.001799583318643272$, respectively.}
Reassociating two affine state updates likewise altered the output in offline reference tests.

\subsection{Projection and State Kernels}
\label{sec:new3_2}
\label{sec:new3_3}

\begin{figure*}[t]
\centering\includegraphics[width=0.96\textwidth]{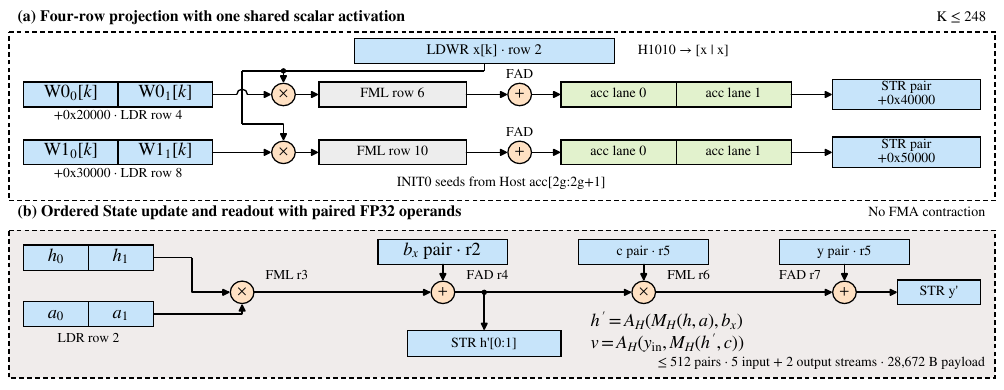}
\widefigurecaption
\caption{Baseline R4 projection (a) and G1 ordered state update and readout for up to 1,024 elements per tile, packed two per 64-bit word (b), where five input streams yield ordered state and readout streams.
Offsets are relative to the arena, and the labels indicate the source rows.}
\label{fig:kernel_detail}
\label{fig:kernel_steps}
\end{figure*}

We map multiple projection output rows to one CGLA call because the rows are independent.
Figure~\ref{fig:kernel_detail}(a) shows the four output rows computed per call by the baseline R4 kernel.
Each 64-bit weight word holds weights from two rows, and both 32-bit lanes receive the same scalar activation.
The two paired streams update separate multiply-add accumulators in ascending $K$ order across tiles of up to 248 inputs.
Each tile starts from the previous partial sum, so processing $M$ outputs requires $\lceil M/4\rceil\lceil K/248\rceil$ calls.

The single-stream G1 state kernel processes up to 1,024 elements per tile, packed two per 64-bit word.
Figure~\ref{fig:kernel_detail}(b) shows five G1 input streams and two output streams carrying the updated state and ordered readout.
For each element, G1 computes the updated state $h'$ before evaluating the readout $v$ from $h'$ with separate multiply and add operations.
The host prepares the decay and injection terms and runs the nonlinear operations sequentially.
It sums the readouts in state-index order for each channel and retains the updated state for the next token.

\subsection{Projection Grouping and Weight Reuse}
\label{sec:new3_4}
\label{sec:new3_5}
\label{sec:depth_method}
\label{sec:optimization64_method}

The baseline R4 computes four output rows per call and leaves many idle PE rows between independent output streams.
We add paired streams to these idle rows and assign a separate multiply-add accumulator to each projection row.
For each input tile, we pack the weights of $R$ rows into a DMA buffer block, and each call processes one block.
This grouping preserves the accumulation order of each row and reduces the number of calls to $\lceil M/R\rceil\lceil K/248\rceil$.

We use R60 for the input projection (\texttt{in\_proj}), step-size projection (\texttt{dt\_proj}), and output projection (\texttt{out\_proj}).
The 30 paired streams of R60 reach the last PE of the 64-PE array.
For the parameter projection (\texttt{x\_proj}), we select R28 with 14 paired streams to limit padding.
For the 80 outputs of this projection, R28 needs 84 rows including 4 padded rows, whereas R60 needs 120 rows including 40 padded rows.
For $M$ outputs, the fraction of useful rows is $M/[R\lceil M/R\rceil]$.
At $M=80$, this fraction is 95.2\% for R28 and 66.7\% for R60.
At $K=1536$, R60 needs 14 calls compared with 21 for R28 but increases row work including padding by 42.9\%.
Using R60 for this projection would save 168 calls per forward but require an additional 6.28 MiB, exceeding the remaining arena capacity of 2.76 MiB.

The library handles one request synchronously per process.
Therefore, on the first forward pass, the library packs each projection matrix into DMA buffers in double data rate (DDR) memory and includes this packing in the model-compute time.
Subsequent forward passes of the same request reuse the weights in the buffers, avoiding repacking and rewriting on the host.
Each call loads its required operands into LMM, and the host continues to manage the recurrent state.
Table~\ref{tab:ssm_ddr} shows that the mixed mapping reserves approximately 500 MiB for the weights of all 24 layers regardless of generation length, leaving approximately 2.76 MiB free.

\begin{table}[t]
\centering\small
\caption{Allocation in DMA buffer space for one Mamba-130M request with R28/R60.
MB and MiB values are rounded in their respective units.}
\label{tab:ssm_ddr}
\begin{tabular}{@{}lrr@{}}
\toprule
Allocation & Payload (MB) & Capacity (MiB) \\\midrule
Entire arena & -- & 512 \\
Available for weights & -- & 503 \\
Weight region with padding & 494 & 500 \\
Remaining capacity & -- & 2.76 \\\bottomrule
\end{tabular}
\end{table}

\subsection{Full-Model Integration}
\label{sec:new3_6}

Each sequence maintains its own recurrent and convolution states and generation position, so sequences can pause and resume independently.
In a ragged batch of up to eight sequences, only the active lanes run.
In all 24 layers, CGLA executes the input, parameter, step-size, and output projections and the state updates with zero CPU fallbacks (Section~\ref{sec:new4_2}).
The host executes convolution, normalization, SiLU, channel reduction, the LM head, and greedy decoding by design.

\begin{figure*}[t]\centering\includegraphics[width=0.95\textwidth]{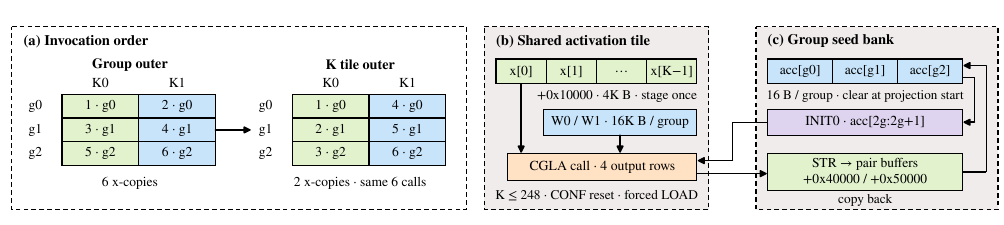}
\widefigurecaption
\caption{Input staging for four-row output with loop interchange and activation and seed reuse.
(a) Invocation order after loop interchange, preserving ascending-$K$ order within each group.
(b) The shared activation tile, staged once across all output groups.
(c) Per-group seed bank holding the seeds of each output group.}\label{fig:runtime_reuse}\end{figure*}

Figure~\ref{fig:runtime_reuse} shows the loop interchange for input staging.
The host writes each activation tile to the DMA buffer once outside the output-group loop.
All $G=\lceil M/R\rceil$ groups share the tile and retain their own seeds and ascending-$K$ order.
For one-token generation under R4, this reduces useful activation writes from $4KG$ to $4K$ bytes, with $8G(R/2)$ bytes for seeds.
The logical volume of host writes decreases from 179.3 MB to 0.75 MB with the same CGLA kernel and weight layout.
All A/B/C configurations reuse staged inputs, and we evaluate the effect of this reuse separately in a one-token R4/G1 ablation (Section~\ref{sec:new4_4}).

\section{Experiments and Results}
\label{sec:new4}

We evaluate whether grouping projection calls and reducing host preparation improve generation time and energy consumption for Mamba-130M.
We measure generation time when these changes reduce projection calls and host preparation.

\subsection{Experimental Setup}
\label{sec:new4_1}
\label{sec:road_methods}

\begin{figure}[t]
\centering\includegraphics[width=0.85\columnwidth]{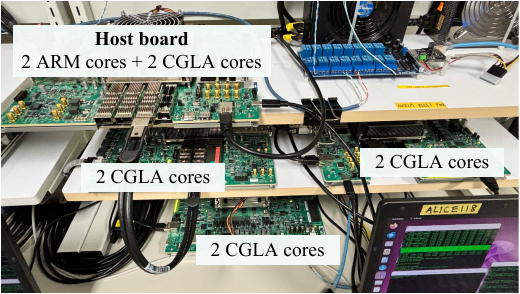}
\caption{CGLA prototype photograph with four VPK180 boards, each with two CGLA cores. The upper-left board hosts the two ARM cores.}
\label{fig:cgla_photo}
\end{figure}

Table~\ref{tab:platform_specs} lists the platform specifications and power-estimation conditions.
Figure~\ref{fig:cgla_photo} shows the four-board CGLA prototype used in these experiments.
We initialize the state to zero, prefill one token with prompt token ID 1, and then generate 1, 10 or 128 tokens.
A request for $N$ tokens runs $N+1$ forwards, one for prefill and $N$ for feedback, including the final feedback.

Model-compute time covers prefill and all feedback forwards.
For configuration C, this interval includes initial placement of weights in DMA buffers in each request, whereas GPU and Jetson timing starts with preloaded weights.
Within model-compute time, we measure the projection and state application programming interfaces (APIs) over nonoverlapping intervals.
Projection API time includes host preparation and tile calls.
Each tile call comprises array configuration (CONF), input transfer to LMM (LOAD), computation (EXEC), and output transfer from LMM (DRAIN).
Subtracting both API times from model-compute time gives the time spent on other work.

The host CPU has two Cortex-A72 cores with a reported maximum frequency of 1.40 GHz.

Numerical verification covers layer-0 projections, initial and recurrent states, single-sequence generation, and ragged batches (Section~\ref{sec:new4_2}).
Short runs compare each target output to the hard32 reference during execution, whereas longer runs save each target projection and layer state for offline comparison.
After verifying numerical agreement, we time runs with the same model, prompt and greedy decoding rule.

We project ASIC energy using Akabe and colleagues' 64-PE CGLA subsystem power coefficient~\cite{imax_access}.
Their synthesis uses Synopsys Design Compiler and Taiwan Semiconductor Manufacturing Company (TSMC) 28 nm standard-cell and static random-access memory (SRAM) libraries at 840 MHz and 10\% average switching activity.
The ASIC timing projection scales device phases by the clock ratio of $840/140=6$.
The resulting time is $T_{\rm ASIC}=T_H+T_I/6$, where $T_I$ sums nonoverlapping CONF, LOAD, EXEC, and DRAIN durations and $T_H$ is the unscaled host remainder.
Section~\ref{sec:discussion_ssm_4} also compares the case where only EXEC is scaled.

Adding the Cortex-A72 active budget of $P_H=0.6485$ W gives a constant budget of 2.4685 W over the modeled compute interval.
All-phase energy is $E_{\rm all}=(P_{64}+P_H)(T_H+T_I/6)$.

\subsection{Generation Performance}
\label{sec:new4_3}
\label{sec:road_results}
\label{sec:optimization64}

\begin{figure*}[tb]
\centering\includegraphics[width=16cm]{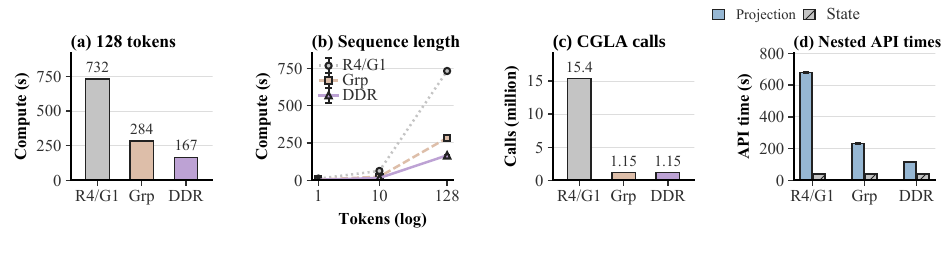}
\widefigurecaption
\caption{Matched Mamba-130M measurements with A as R4/G1, B as Grp and C as DDR.
(a) Model-compute median and min--max range at 128 tokens.
(b) The same statistics at 1, 10 and 128 tokens.
(c) CGLA call counts.
(d) Breakdown of projection and state API times across five runs.}
\label{fig:matched_compute}
\end{figure*}

Figure~\ref{fig:matched_compute} shows five matched blocks comparing projection grouping and weight reuse at 128 generated tokens.
The metrics are model-compute time, CGLA calls, and projection and state API times.
Median model-compute time decreases from 732 s in A to 284 s with grouping in B, then to 167 s with DMA-buffer weight reuse in C.
Grouping reduces model-compute time by 61.2\% and the number of CGLA calls by 92.5\%.
With the same number of calls, weight reuse further shortens model-compute time by 41.2\%.
The overall reduction is 77.2\%.
The median times correspond to speedups of $2.58\times$ for A/B, $1.70\times$ for B/C, and $4.38\times$ for A/C.
Across the five paired A/C blocks, the speedups range from $4.37\times$ to $4.40\times$ with absolute reductions of 563 to 568 s.

\begin{table}[t]
\centering\small
\caption{Settings varied across A, B and C in the matched generation comparison.}
\label{tab:ssm_abc}
\begin{tabular}{@{}lll@{}}
\toprule
Configuration & Projection group & Weight reuse \\\midrule
A & R4 & Off \\
B & R28/R60 & Off \\
C & R28/R60 & On \\\bottomrule
\end{tabular}
\par\smallskip
\begin{minipage}{\columnwidth}\footnotesize
All configurations enable input broadcast, state reuse, state streaming, and projection input reuse.
\end{minipage}
\end{table}

We compare the three configurations in Table~\ref{tab:ssm_abc} to isolate the effects of projection grouping and weight reuse.
Only C retains packed weights in the mapped DMA buffers between forwards.
We disable weight caching in operating system (OS) space and configuration reuse in all three configurations.
To limit order effects, we rotate generation lengths and vary the order of A, B, and C across five independent blocks.
Each process starts without warm-up, and both host cores run at 1.4 GHz throughout.
At 128 generated tokens, each projection family executes 3,096 dispatches across 24 layers and 129 forwards.
Each dispatch is one matrix-vector operation at a given layer and position.
Each configuration also executes 74,304 logical state tiles with zero target fallbacks.
The projection dispatches are the same across configurations, but grouping reduces the total number of CGLA calls after tiling from 15,368,544 in A to 1,145,520 in both B and C.

To identify the source of the savings, we examine the projection and state-update times in the process with median model-compute time for each configuration.
Projection API time decreases from 681 s in A to 233 s in B and 116 s in C, while state API time remains near 40.2 s.
The projection API thus accounts for nearly all of the savings, 448 s from A to B and 117 s from B to C.
In C, subtracting the rounded API times from the median leaves approximately 10.8 s for host convolution, normalization, nonlinearities, and control.
As projection time falls, the state API accounts for a larger share of model-compute time (Section~\ref{sec:discussion_ssm_1}).

\subsection{Software Analysis}
\label{sec:new4_4}
\label{sec:new4_6}
\label{sec:depth_evaluation}

We benchmark four projection shapes with R4, R28, and R60 and compare grouped state updates with the G1 baseline.
We time packing, staging, API calls and output handling in five processes per condition.
We verify hard32 agreement for 304 outputs.
For the step-size projection, R60 reduces the call count from 384 to 26 relative to R4 and median latency from 9.97 to 3.51 ms.
R60 also achieves the lowest median latency for the input and output projections.
Relative to R4, their medians fall from 113.5 to 48.3 ms and from 52.8 to 23.2 ms, respectively.
For the parameter projection, the median is lower with R28 at 2.98 ms than with R60 at 3.80 ms.
For this shape, reducing the work on padded rows offsets the cost of the additional calls (Section~\ref{sec:new3_4}).

At 10,240 state elements, 10-stream grouping replaces ten G1 calls with one and reduces the median latency from 3.62 to 3.36 ms.
At 1,024 elements, both kernels make one call, and grouping increases the median latency from 0.543 to 0.618 ms.
Because the benefit of state grouping reverses at the smaller size, all configurations retain G1 for state updates in the integrated A/B/C comparison.

We also run separate controlled experiments to examine the effects of host weight preparation and input writes on compute time.
One uses the one-token R4/G1 configuration to evaluate reuse of inputs staged by the host.
Preparing each input tile only once on the host reduces model-compute time by 9.75\% to 11.7 s.
Changing the workspace or tile-local settings leaves latency at 12.9--13.0 s, and disabling input-staging reuse returns latency to the same range.
For this ablation, we use the phase-wise energy model $P_H T_H + (P_I + P_{H,\rm idle}) T_I / 6$.
The model assigns 0.6485 W to the active host and 0.2487 W to the idle host, with device bounds set by 8 PEs and by 12 PEs.
Under these bounds, reusing inputs reduces modeled energy from 4.76--4.88 J to 3.95--4.07 J.
The 128-token comparison instead uses a constant power budget for all 64 modeled PEs and the host (Section~\ref{sec:new4_1}).

In a separate five-block one-token experiment, we test whether projection grouping affects the benefit of DMA-buffer weight reuse.
With workspace and state-stream reuse disabled, we add weight reuse to R4/G1 and R28/R60 separately.
In the paired measurements, weight reuse saves an average of 0.55 s under R4/G1 and 0.50 s under R28/R60.
The 0.05 s difference is within measurement uncertainty.

Table~\ref{tab:ssm_staging} reports time by operation when generating 10 tokens.
Weight reuse reduces host repacking time from 2.95 s to 6.7 ms and repeated writes to DMA buffer space from 6.69 s to 7.0 ms.
Tile API time decreases from 8.93 to 8.81 s.
In the matched one-token runs, median prefill time increases from 2.28 s in B to 2.54 s in C, while median feedback time decreases from 2.20 to 1.29 s.
Over the 128-token C runs, the 96 initial weight placements are reused 12,288 times.

\begin{table}[t]
\centering\small
\caption{Ten-token staging profile, one instrumented process each for B and C, with model compute within 0.5\% of the five-process medians.}
\label{tab:ssm_staging}
\begin{tabular}{@{}lrr@{}}
\toprule
Counter & B & C \\\midrule
Repeated weight packing (s) & 2.95 & 0.00670 \\
Repeated DMA buffer stores (s) & 6.69 & 0.00695 \\
Tile API (s) & 8.93 & 8.81 \\
Repeated logical staging & 4.01 GB & 4.11 MB \\
Initial DMA buffer placement (s) & -- & 1.19 \\
Initial DMA buffer placement payload & -- & 494 MB \\\bottomrule
\end{tabular}
\end{table}

\subsection{Numerical Validation}
\label{sec:new4_2}
\label{sec:road_validation}

To evaluate the faster mappings, we verify bitwise agreement with hard32, measure error against ordered IEEE FP32, and compare the tokens selected by greedy decoding.
All retained target outputs match hard32 bitwise in the one-, ten-, and 128-token R4/G1 traces and the B2, B4, and B8 ragged runs.
These runs completed without guard failures, nonfinite values, or CPU fallback.
Outside the timed interval, we also checked the A/B/C timing outputs against the saved CGLA outputs and found bytewise agreement.
In separate one-token runs for all three configurations, logits, selected tokens, and final convolution and SSM states matched the hard32 reference.

\begin{figure*}[tb]
\centering\includegraphics[width=16cm]{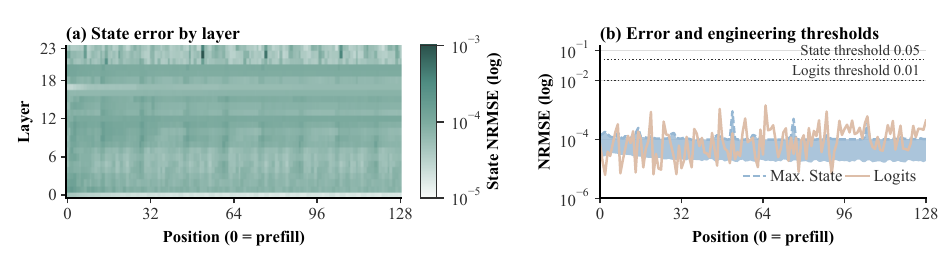}
\widefigurecaption
\caption{R4/G1 on the CGLA versus ordered IEEE FP32 (128 tokens).
(a) Per-layer State NRMSE (position 0 is prefill).
(b) Per-position State maximum, across-layer range, and logits NRMSE.
Dotted lines mark the 0.05 State and 0.01 logits NRMSE thresholds, and error axes are logarithmic.}
\label{fig:native_state_error}
\end{figure*}

For an $n$-element CGLA tensor with elements $x_i$ and ordered IEEE FP32 reference elements $r_i$, the normalized root-mean-square error (NRMSE) is
\begin{equation}
 \operatorname{NRMSE}=\frac{\sqrt{\frac1n\sum_{i=1}^{n}(x_i-r_i)^2}}{\max(\sqrt{\frac1n\sum_{i=1}^{n} r_i^2},10^{-12})}.
\end{equation}
We set NRMSE thresholds of 0.01 for logits and 0.05 for per-layer states and require greedy-token agreement of 1.0 before full-model evaluation.
Against ordered IEEE FP32, all six conditions yield finite values within the error thresholds and greedy-token agreement of 1.00 (Table~\ref{tab:ssm_validation}).
In the 128-token R4/G1 trace, the maximum logits and state NRMSE are $1.41\times10^{-3}$ and $8.90\times10^{-4}$, respectively.
As shown in Figure~\ref{fig:native_state_error}, state error varies with token position in the layer-by-position trace without increasing monotonically.
The largest state NRMSE occurs at layer 22 and position 52, where the maximum absolute error is 0.0179 and the root-mean-square error (RMSE) is $1.64\times10^{-4}$.
The largest NRMSE among the saved projection tensors is 0.00101 for the output projection at the same layer and position.

We test independent pause and resume in ragged workloads by dispatching only active lanes, including in a checkpoint test (Table~\ref{tab:nativecoverage}).
The complete B2, B4, and B8 outputs match hard32 bitwise.
Against ordered IEEE FP32, active greedy decisions agree in 3/3, 10/10, and 20/20 cases, respectively (Table~\ref{tab:ssm_validation}).

\begin{table}[tb]
\centering\small
\setlength{\tabcolsep}{3pt}
\caption{Workloads of the R4/G1 validation on the CGLA.
The projection column counts dispatches per family, and State counts logical tiles.}
\label{tab:nativecoverage}
\begin{tabular}{@{}lrrr@{}}\toprule
Workload & Projection dispatch & State tiles & CGLA calls\\\midrule
1 token & 48 & 1,152 & 238,272\\
10 tokens & 264 & 6,336 & 1,310,496\\
128 tokens & 3,096 & 74,304 & 15,368,544\\
B2 ragged (3 active) & 120 & 2,880 & 595,680\\
B4 ragged (10 active) & 336 & 8,064 & 1,667,904\\
B8 ragged (20 active) & 672 & 16,128 & 3,335,808\\
B8 checkpoint (36 active) & 1,056 & 25,344 & 5,241,984\\\bottomrule
\end{tabular}
\end{table}

\begin{table}[t]
\centering\small
\caption{Maximum logits and State NRMSE of R4/G1 against ordered IEEE FP32 and greedy agreement by condition.
Ragged maxima are across the three listed schedules and both occur in B8, and greedy decisions are listed for B2, B4, and B8 in that order.}
\label{tab:ssm_validation}
\setlength{\tabcolsep}{3pt}
\begin{tabular}{@{}lccc@{}}
\toprule
Condition & Logits NRMSE & State NRMSE & Greedy match \\\midrule
1 token & $7.06\times10^{-5}$ & $1.50\times10^{-4}$ & 1.00 \\
10 tokens & $3.23\times10^{-4}$ & $1.80\times10^{-4}$ & 1.00 \\
128 tokens & $1.41\times10^{-3}$ & $8.90\times10^{-4}$ & 1.00 \\
B2/B4/B8 ragged & 0.00211 & 0.000213 & 3/3, 10/10, 20/20 \\\bottomrule
\end{tabular}
\end{table}

\subsection{Platform Comparison and Energy}
\label{sec:new4_5}
\label{sec:gpu_comparison}
\input{tables/platform_specs}

\begin{figure*}[tb]
\centering\includegraphics[width=\textwidth]{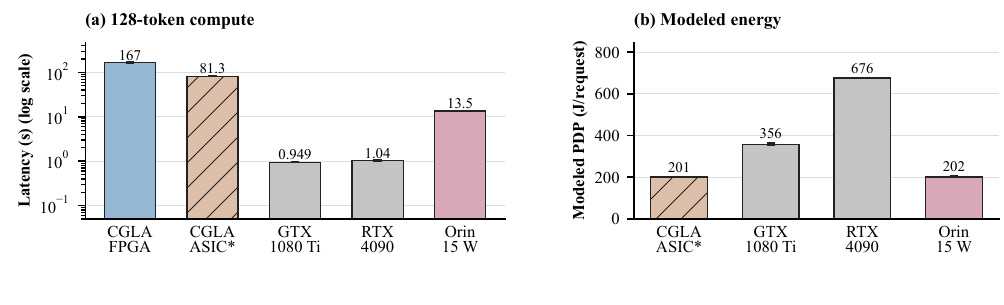}
\widefigurecaption
\caption{Mamba-130M with a batch size of 1 and 128 generated tokens.
(a) Model-compute time on a logarithmic axis.
(b) Modeled PDP.
We use a 2.4685 W budget and all-phase scaling for CGLA ASIC*, nominal GPU-plus-host budgets for GTX and RTX, and 15 W mode for Orin (Table~\ref{tab:platform_specs}).}
\label{fig:gpu_comparison}
\end{figure*}

Figure~\ref{fig:gpu_comparison} compares model-compute time and modeled energy per request across platforms.
We multiply measured or projected compute time by the reference power budget to obtain the power--delay product (PDP) in joules per 128-token request.
Bars show medians and whiskers show minima and maxima over five runs each for CGLA and Jetson and three per desktop GPU.
Hatching marks the all-phase ASIC projection.

The GTX 1080 Ti, RTX 4090, and Jetson use the same model binary and an unfused eager PyTorch FP32 backend with TensorFloat-32 (TF32) and autocast disabled.
The backend preserves convolution, recurrence, residuals, normalization, and the shared embedding and head.
GTX, RTX, and Jetson use PyTorch 2.7.0+cu126, 2.2.1+cu121, and 2.15.0+cu132, respectively.
On Jetson, the backend uses \texttt{torch.mv} for projections and sequential tensor operations for recurrent updates.
On each platform, we check the saved logits and all layer states against the thresholds set for ordered IEEE FP32.
All 48, 264 or 3,096 layer--position pairs meet the thresholds.

For each condition, we time three independent processes on each desktop GPU and five on Jetson in 15 W mode.
We omit warm-up and trace capture and use CUDA synchronization to bound prefill and each feedback forward, so the timings include first-use dispatch costs.
At 128 tokens, median model-compute time is 0.949 s on the GTX 1080 Ti, 1.04 s on the RTX 4090, and 13.45 s on Jetson at 15 W.
The CGLA FPGA takes 167 s over the same interval.

Under nominal budgets, the modeled reference energies are 356 J for GTX 1080 Ti, 201.76 J for Jetson 15 W, and 676 J for RTX 4090.
The recorded GPU power caps of 280 and 250 W correspond to combined cap-based budgets of 405 and 450 W (Table~\ref{tab:platform_specs}).
The cap-based budgets give approximately 384 J for GTX 1080 Ti from $0.949\times405$ and 468 J for RTX 4090 from $1.04\times450$.
Under all-phase scaling, projected CGLA compute time exceeds that of both desktop GPUs, while its energy per request is lower than both at nominal power.

\section{Discussion}
\label{sec:new5}
\label{sec:road_discussion}

Grouping reduces the number of projection calls, and DMA-buffer weight reuse reduces host preparation.
We compare the time remaining in the projection and state APIs.

\subsection{Projection Grouping, Weight Reuse, and Bottleneck Shift}
\label{sec:discussion_ssm_1}
\label{sec:discussion_ssm_2}
\label{sec:discussion_ssm_3}

Grouping reduces latency only when the savings from fewer calls offset the additional padding, memory requirements, and scheduling overhead.
For the 80-output parameter projection, R60 reduces the call count from 21 to 14 relative to R28.
The additional padding increases row work by 42.9\%, and median latency increases from 2.98 to 3.80 ms.
R60 would also require an additional 6.28 MiB, which exceeds the 2.76 MiB arena margin.
The full model therefore uses R28 for the parameter projection and R60 for the other projections.

Grouping and DMA-buffer weight reuse reduce median model-compute time by 77.2\%, although they reduce different costs.
From A to B, grouping reduces the number of CGLA calls by 92.5\%.
The call count is the same in B and C.
Configuration C reuses the weights in DMA buffers within each request, avoiding repeated host preparation.
The ten-token profile attributes the savings from reuse to host packing and writes to DMA buffer space.
In the paired one-token factorial comparison, weight reuse saves a similar amount of time under R4/G1 and R28/R60.
After both changes, the projection API still takes 116 s.
The G1 state API takes 40.2 s, or 24.1\% of the 167 s spent in model compute.
By Amdahl's law, the upper bound on further model-compute speedup is $3.28\times$ if all projection API time is eliminated and the remaining 51 s is fixed.
In that limiting case, the ordered state update required for each token accounts for the largest remaining cost.

\subsection{Energy Scaling Sensitivity and Architectural Implications}
\label{sec:discussion_ssm_4}

We apply the same 2.4685 W ASIC-plus-host budget to three timing scenarios for the five 128-token C runs.
Applying this budget to the measured FPGA compute time of 167 s gives 412 J.
The EXEC-only projection gives 157 s and 387 J, compared with 81.3 s and 201 J for all-phase scaling.
All five all-phase CGLA values fall below all three nominal-power GTX 1080 Ti values, whose median is 356 J.
Scaling EXEC alone places CGLA above that median because the projected time savings no longer include LOAD, DRAIN, and CONF.
For Jetson Orin in 15 W mode, the nominal estimate of 201.76 J differs from the all-phase CGLA median by 0.5\%, and the ranges overlap.

\subsection{Limitations and Future Directions}
\label{sec:discussion_ssm_5}
\label{sec:study_limitations}

Larger checkpoints, longer prefills, concurrent requests, and Mamba-2's SSD would extend workload coverage.
For full-model execution, we will combine multi-stream state updates with grouped projections in token order and evaluate overlap between DMA transfers and computation.
The platform comparison will include standalone Cortex-A72 timing under matched conditions and board-level power measurements over a common compute interval.

\section{Conclusion}
\label{sec:new6}
\label{sec:road_conclusion}

We implement ordered Mamba-130M projections and state updates on the CGLA FPGA prototype, with recurrent state managed by the host.
The verified Mamba outputs matched the hard32 reference bitwise.
In five matched runs at 128 generated tokens, grouping independent projection rows reduces the call count by 92.5\%.
Median model-compute time decreases from 732 to 284 s, a reduction of 61.2\%.
With the same number of calls, per-request DMA-buffer weight reuse avoids repeated host preparation and brings the median to 167 s.
The overall reduction is 77.2\%.

For the same compute interval, the all-phase ASIC projection gives 81.3 s.
Measured medians are 0.949 s on the GTX 1080 Ti, 1.04 s on the RTX 4090, and 13.45 s on Jetson in 15 W mode.
Energy per request is 201 J for the CGLA ASIC projection, 356 J for the GTX 1080 Ti and 676 J for the RTX 4090 at nominal power.
At 128 generated tokens, the projected CGLA subsystem yields 0.64 tokens per joule, 3.4 times the RTX 4090 estimate of 0.19 tokens per joule.
Future work includes larger checkpoints, longer prefill, concurrent requests, and the structured state-space duality (SSD) of Mamba-2.

\bmsubsection*{Acknowledgments}
We acknowledge the activities of the VLSI Design and Education Center (VDEC), The University of Tokyo, in collaboration with NIHON SYNOPSYS G.K.

\bmsubsection*{Funding}
This work was supported by the Japan Science and Technology Agency's ALCA-Next Program under grant JPMJAN23F4 and by JSPS Grants-in-Aid for Scientific Research under grant 22H00515.

\bmsubsection*{Conflicts of Interest}
The authors declare no conflicts of interest.

\bmsubsection*{Data Availability Statement}
The source code and experiment records that support the findings of this study will be made publicly available immediately upon acceptance.

\bibliography{references}
\end{document}

%% file: tables/platform_specs.tex
\begin{table*}[tb]
\centering\small
\caption{Hardware specifications and reference power budgets of the compared platforms.}
\label{tab:platform_specs}
\setlength{\tabcolsep}{2.5pt}
\begin{tabular}{@{}>{\raggedright\arraybackslash}p{.21\textwidth}>{\raggedright\arraybackslash}p{.14\textwidth}rr>{\raggedright\arraybackslash}p{.15\textwidth}>{\raggedright\arraybackslash}p{.12\textwidth}>{\raggedright\arraybackslash}p{.15\textwidth}@{}}
\toprule
Platform & Host CPU & \shortstack[r]{PEs /\\CUDA cores} & Clock (MHz) & Off-chip memory & On-chip LMM & \shortstack[l]{Reference power\\budget (W)}\\\midrule
CGLA FPGA (VPK180) & Cortex-A72 & 64 & 140 & LPDDR4 & 512 KiB allocated & --\\
CGLA ASIC (28 nm model) & Cortex-A72 & 64 & 840 & -- & 32 KiB/PE & 1.82\\
GTX 1080 Ti & Separate x86 Host & 3584 & -- & 11 GB GDDR5X & -- & 375 (nom.), 405 (cap)\\
RTX 4090 & Separate x86 Host & 16384 & -- & 24 GB GDDR6X & -- & 650 (nom.), 450 (cap)\\
Jetson AGX Orin & Cortex-A78AE & -- & -- & LPDDR5 & -- & 15\\
\bottomrule\end{tabular}
\par\smallskip\begin{minipage}{\textwidth}\fontsize{8}{9.5}\selectfont
The FPGA runtime uses depth 64 and allocates 512 KiB of LMM.
The synthesis coefficient of 1.82 W assumes 32 KiB per PE for 64 PEs, giving 2,048 KiB of modeled LMM.
GPUs list nominal and cap-based GPU-plus-Host budgets, and Jetson uses its verified 15 W mode budget.
Dashes denote unpinned or unmeasured entries.
\end{minipage}
\end{table*}